\documentclass[aps,pre,reprint,superscriptaddress]{revtex4-2}
\usepackage[utf8]{inputenc}
\usepackage[T1]{fontenc}
\usepackage{amsmath,amssymb,amsfonts,amsthm}
\usepackage{mathrsfs}
\usepackage{newtxtext}
\usepackage{graphicx}
\usepackage{hyperref}
\hypersetup{
    colorlinks=true,
    linkcolor=blue,
    citecolor=blue,
    urlcolor=blue
}

\numberwithin{equation}{section}

\begin{document}
	
\title{Mutual Linearity and Multilinearity of Cycle Fluxes
	in Nonequilibrium Networks}

\author{Yiran Qiu}
\affiliation{School of Mathematical Sciences,
	Peking University, Beijing 100871, China}

\author{Hao Ge}
\email{haoge@pku.edu.cn}
\affiliation{Beijing International Center for Mathematical Research
	(BICMR) and Biomedical Pioneering Innovation Center (BIOPIC),
	Peking University, Beijing 100871, China}

\date{\today}

\begin{abstract}
Many biochemical processes, including product synthesis and kinetic proofreading, proceed through repeated reaction cycles. The fluxes through these cycles help determine how probability flows are distributed among competing pathways, and thus affect the function of a nonequilibrium network. Stationary edge currents describe net probability transport, but do not distinguish the rates at which different directed cycles are completed. Here we study stationary cycle fluxes, defined as the long-time completion rates of directed simple cycles, in finite irreducible continuous-time Markov networks. We show that as a single directed transition rate is varied, the joint response of stationary cycle fluxes, edge currents, and state probabilities traces a straight line. Each observable is a fractional-linear function of the controlled rate, with a common denominator across all observables. When $n$ directed rates are varied simultaneously, their joint response lies in an affine subspace of dimension at most $2^n-1$. We also show that perturbations within one of two modules
connected by a single bidirectional bridge rescale all
cycle fluxes in the other by a common factor, and that
scaling outgoing rates at selected states, motivated by
state-energy perturbations, rescales all cycle fluxes
throughout the network. A five-state example attains the bound for $n=2$, showing
that the cycle-flux response can have a larger affine
dimension than the edge-current response. An adapted kinetic model of T7 DNA polymerase illustrates these relations for productive nucleotide incorporation and exonuclease proofreading during DNA replication. These results
constrain how activity is redistributed among functional
pathways under changes in reaction rates.
\end{abstract}

\maketitle

\section{Introduction}

In nonequilibrium biochemical networks, processes such as product synthesis, directed motion, kinetic proofreading, and futile fuel hydrolysis proceed through repeated reaction cycles
\cite{schnakenberg1976,hill1989,seifert2012,jiang2004}.
Cycle fluxes determine functional fluxes whose ratios quantify
biological performance: the ratio of incorrect to correct
product formation measures error discrimination, while the
ratio of ATP consumption to forward stepping measures the
energetic cost of molecular-motor motion \cite{mallory2020}.
An important question is how these cycle fluxes respond to changes
in selected reaction rates.

Exact response relations are already known for stationary edge currents.
Harunari \textit{et al.} \cite{harunari2024} showed that, when the
forward and backward transition rates along a single edge are varied,
stationary edge currents are affinely related.
Later work extended the affine current relations to
simultaneous perturbations of several edges
\cite{dalcengio2025,khodabandehlou2025}.
For single-edge perturbations, Bebon and Speck
\cite{bebon2026} established mutual linearity for a broader
class of steady-state observables, including state
observables and additive transition-counting observables.

To study analogous response relations for cycle fluxes,
we build on established cycle descriptions of
nonequilibrium kinetics.
Hill developed a theory of biochemical cycle kinetics that relates
cycle fluxes to reaction rates and free-energy transduction
\cite{hill1989}.
Schnakenberg formulated a network theory in which cycle currents
and affinities describe stationary transport and entropy production
\cite{schnakenberg1976}.
Trajectory-based cycle decompositions provide a probabilistic
description of cycle fluxes in Markov chains, with directed cycle
fluxes defined through the frequencies of cycle completions
\cite{jiang2004}. More recently, Jiang, Wu, and Jia \cite{jiang2023cycle} compared
loop-erased and spanning-tree cycle currents and studied their
large deviations and fluctuation theorems.
Wang \textit{et al.} \cite{wang2026cycle} analyzed the response of
cycle fluxes to time-dependent perturbations around a nonequilibrium
steady state.

Stationary edge currents and directed cycle fluxes describe
different aspects of the dynamics. An edge current measures
the net rate of transitions across an edge, whereas a directed
cycle flux measures the rate at which a specified cycle is
completed along a stochastic trajectory \cite{jiang2004}.
Although stationary edge currents can be expressed in terms
of net cycle fluxes, they aggregate contributions from
different cycles and do not determine individual directed
cycle fluxes in general. These cycle fluxes cannot generally
be expressed as linear combinations of state probabilities
and single-transition fluxes with rate-independent
coefficients. Moreover, cycle-completion counts depend on the order of transitions
and are not, in general, additive transition-counting
observables on the original state space. Their response
is therefore not directly covered by the existing
mutual-linearity results.

In many applications, a small number of functionally relevant
cycles can be identified within a network containing many
individual transitions. Exact relations among these cycle
fluxes would therefore provide a concise description of how
functional pathways respond to changes in reaction rates.

Here we derive exact relations governing the response of stationary
cycle fluxes to finite changes in transition rates. Using determinantal
formulas and rooted spanning-forest representations, we establish
affine relations among stationary cycle fluxes, edge currents, and
state probabilities when a single transition rate is varied. We then
identify topological constraints on these relations. In particular, when two modules are connected by a single
bidirectional bridge, perturbations within one module rescale
all cycle fluxes in the other by a common factor. For simultaneous
changes in $n$ directed transition rates, we show that the joint
response lies in an affine subspace of dimension at most $2^n-1$,
with tighter bounds when controlled transitions share a source
state. We also show that scaling outgoing rates at selected states,
as motivated by state-energy perturbations, rescales all
cycle fluxes throughout the network by a common factor. These results constrain how activity is redistributed among
functional cycles under changes in reaction rates. We illustrate
their implications using an adapted kinetic model of T7 DNA polymerase,
where cycle fluxes distinguish productive nucleotide incorporation
and exonuclease proofreading pathways during DNA replication.
A five-state example further shows that both directed and net cycle
fluxes can have a larger affine response dimension than stationary
edge currents under the same rate perturbations.

\section{Model and stationary cycle observables}\label{sec:setup}

\subsection{Continuous-time Markov chains and edge currents}

We consider a continuous-time Markov jump process
$\xi=\{\xi_t\}_{t\geq 0}$ on a finite, strongly connected directed
network $\mathcal G=(\mathcal X,\mathcal E)$, where
$\mathcal X=\{1,\dots,N\}$ is the state space and $\mathcal E$
is the set of directed edges. For $x\neq y$, the transition rate
$q_{xy}$ is positive if $x\to y\in\mathcal E$ and zero otherwise.
The transition-rate matrix $Q=(q_{xy})_{x,y\in\mathcal X}$ has diagonal
entries
\begin{equation*}\label{eq:Q_diag}
	q_{xx}=-q_x=-\sum_{y\neq x}q_{xy},
	\qquad x\in\mathcal X,
\end{equation*}
where $q_x$ is the total rate of leaving state $x$.

Let $p_x(t)=\mathbb P(\xi_t=x)$. The state probabilities satisfy
the master equation
\begin{equation*}\label{eq:master_eq}
	\frac{\mathrm d p_x(t)}{\mathrm dt}
	=\sum_{y\in\mathcal X}p_y(t)q_{yx},
	\qquad x\in\mathcal X.
\end{equation*}
The process is irreducible and therefore has a unique stationary
distribution $\pi=(\pi_x)_{x\in\mathcal X}$, with $\pi_x>0$ for
all $x\in\mathcal X$, characterized by
\begin{equation*}\label{eq:stationary_cond}
	\pi Q=0,
	\qquad \sum_{x\in\mathcal X}\pi_x=1.
\end{equation*}

For a directed edge $e=x\to y\in\mathcal E$, write
$q_{+e}=q_{xy}$ and $q_{-e}=q_{yx}$ for the forward and backward
transition rates, respectively. The stationary edge current
in the orientation of $e$ is
\begin{equation*}\label{eq:edge_current_def}
	J_e=J_{xy}:=\pi_xq_{xy}-\pi_yq_{yx}
	=\pi_xq_{+e}-\pi_yq_{-e}.
\end{equation*}

At equilibrium, the stationary distribution satisfies detailed balance,
$\pi_xq_{xy}=\pi_yq_{yx}$ for all $x,y\in\mathcal X$, so all stationary
edge currents vanish. In a nonequilibrium steady state (NESS),
detailed balance is violated for at least one pair of states,
giving rise to nonzero stationary currents. In either case,
stationarity implies current conservation at every vertex:
\begin{equation*}\label{eq:kcl_local}
	\sum_{y\neq x}J_{xy}
	=\sum_{y\neq x}(\pi_xq_{xy}-\pi_yq_{yx})=0,
	\qquad x\in\mathcal X.
\end{equation*}

\subsection{Cycle fluxes and rooted-forest representations}

A directed simple cycle $c=(i_1,\dots,i_s)$ of length $s\geq 2$
consists of distinct states with allowed transitions
$i_1\to i_2,\dots,i_s\to i_1$. Cyclic permutations represent
the same directed cycle. We write
$c^-=(i_1,i_s,\dots,i_2)$ for the reversed cycle.

We count cycle completions by loop erasure
\cite{jiang2004}: whenever the trajectory returns to a state
on its current loop-erased path, the resulting cycle is recorded
and erased from that path. Let $N_c(t;\omega)$ be the number
of times cycle $c$ is recorded up to time $t$.
The stationary cycle flux is the almost-sure limit \cite{jiang2004}
\begin{equation*}\label{eq:cycle_flux_ergodic}
	w_c:=\lim_{t\to\infty}\frac{N_c(t;\omega)}{t},
	\qquad \text{a.s.},
\end{equation*}
which is deterministic and independent of the initial state.
The directed cycle fluxes $w_c$ and $w_{c^-}$ are nonnegative
and generally differ. Their difference $w_c-w_{c^-}$ is the
net cycle flux in the orientation of $c$, with $w_{c^-}=0$
if the reversed cycle is not allowed.

Let $\mathcal C_\infty$ denote the set of allowed directed simple
cycles. For $x\neq y$, the loop-erased trajectory decomposition gives \cite{jiang2004}
\begin{equation}\label{eq:transition_flux_decomp}
	\pi_xq_{xy}
	=\sum_{c\in\mathcal C_\infty}
	w_c\,\mathbf 1_{\{x\to y\in c\}}.
\end{equation}
For an edge $e=x\to y$, define the signed cycle incidence
\[
I_c(e):=\mathbf 1_{\{x\to y\in c\}}
-\mathbf 1_{\{y\to x\in c\}}.
\]
Subtracting the reverse transition flux then yields \cite{jiang2004}
\begin{equation*}\label{eq:circulation_decomp}
	J_e=\sum_{c\in\mathcal C_\infty}w_c I_c(e).
\end{equation*}
Detailed balance holds if and only if $w_c=w_{c^-}$ for every
$c\in\mathcal C_\infty$ \cite{jiang2004}.
A two-step cycle contains both orientations of its edge, so
$I_c(e)=0$ for every $e$ and it contributes no net edge current.

To express the cycle fluxes in terms of transition rates,
let $\mathcal F_R$ be the set of spanning forests rooted at
a nonempty vertex set $R\subseteq\mathcal X$. Each component
contains exactly one root, and all edges are directed toward
that root. Thus, each non-root vertex has one outgoing edge,
while roots have none. Define
\begin{equation}\label{eq:forest_polynomial}
	\tau_R:=
	\sum_{\mathcal T\in\mathcal F_R}
	\prod_{(u\to v)\in\mathcal T}q_{uv}.
\end{equation}
We abbreviate $\tau_{\{i_1,\dots,i_s\}}$ as
$\tau_{i_1,\dots,i_s}$. In particular, $\tau_x$ is the sum
of the weights of spanning trees directed toward $x$.

For $H\subseteq\mathcal X$, let $D(H)=\det Q_{H,H}$,
with $D(\varnothing)=1$.
The stationary distribution and cycle fluxes have the
determinantal representations \cite{jiang2004}
\begin{equation*}\label{eq:pi_omega_det}
	\begin{aligned}
		\pi_x
		&=\frac{D(\mathcal X\setminus\{x\})}
		{\sum_{y\in\mathcal X}D(\mathcal X\setminus\{y\})},\\
		w_c
		&=(-1)^{s-1}
		\left(\prod_{k=1}^{s}q_{i_k i_{k+1}}\right)
		\frac{D(\mathcal X\setminus V(c))}
		{\sum_{y\in\mathcal X}D(\mathcal X\setminus\{y\})},
	\end{aligned}
\end{equation*}
where $c=(i_1,\dots,i_s)$, $V(c)=\{i_1,\dots,i_s\}$,
and $i_{s+1}=i_1$.
The all-minors matrix-tree theorem \cite{chaiken1982} gives
\begin{equation*}\label{eq:ammtt_identity}
	D(\mathcal X\setminus R)=(-1)^{N-|R|}\tau_R.
\end{equation*}

Writing $\Delta=\sum_{y\in\mathcal X}\tau_y$, we therefore obtain
\begin{equation}\label{eq:pi_omega_forest}
	\begin{aligned}
		\pi_x&=\frac{\tau_x}{\Delta},\\
		w_c&=\frac{\left(\prod_{k=1}^{s}q_{i_k i_{k+1}}\right)
			\tau_{V(c)}}{\Delta},\\
		J_e&=\frac{\tau_xq_{xy}-\tau_yq_{yx}}{\Delta},
		\qquad e=x\to y.
	\end{aligned}
\end{equation}
These representations give a common denominator for state
probabilities, cycle fluxes, and edge currents. Their numerators
and denominator are polynomials in the transition rates, whose
structure will determine the response relations below.

\begin{figure*}[t]
	\centering
	\includegraphics[width=0.85\textwidth]{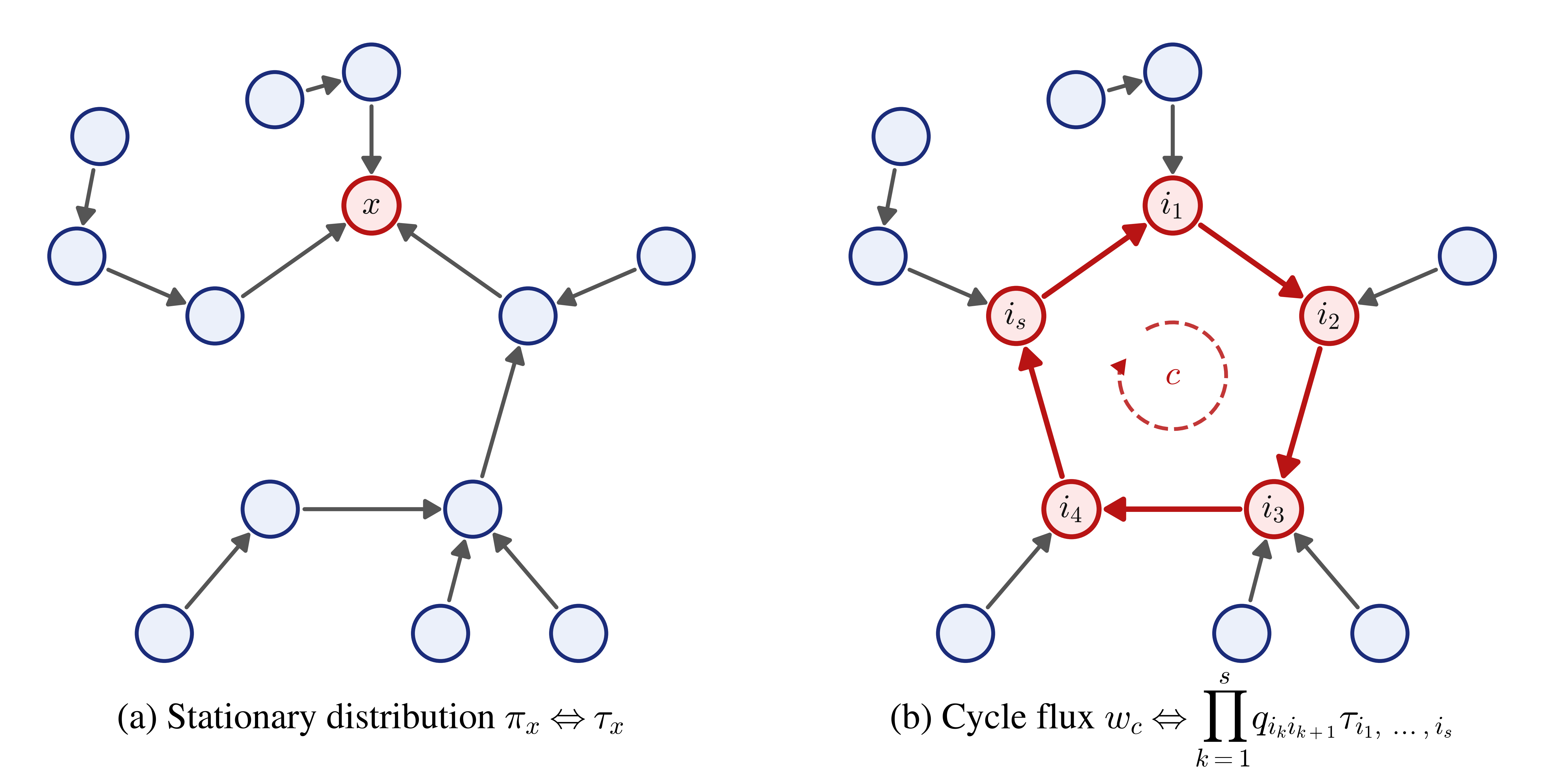}
    \caption{Rooted spanning-tree and rooted spanning-forest representations of nonequilibrium steady-state observables. (a) The numerator of the stationary probability $\pi_x$ is the sum of the weights of spanning trees rooted at $x$. (b) The numerator of the cycle flux $w_c$ is the sum of the weights of subgraphs consisting of $c$ and spanning forests rooted at its vertices.}
	\label{fig:ammtt_illustration}
\end{figure*}

As shown in Fig.~\ref{fig:ammtt_illustration}, the numerator of $w_c$ in Eq.~\eqref{eq:pi_omega_forest} is the product of the rates along $c$ and the forest
polynomial $\tau_{V(c)}$. Equivalently, it sums the weights
of all subgraphs consisting of $c$ together with a spanning
forest rooted at its vertices, with every other vertex
directed toward the cycle.

\section{Exact affine relations under a single-rate control}\label{sec:single_perturbation}

We first vary a single directed transition rate $q=q_{ab}>0$,
keeping all other off-diagonal rates fixed. Let $c$ be an allowed
directed cycle containing $a\to b$, and let $\mathcal O$ be any
observable in the family
\[
\{w_{c'}:c'\in\mathcal C_\infty\}
\cup\{J_e:e\in\mathcal E\}
\cup\{\pi_x:x\in\mathcal X\}.
\]

\subsection{Fractional-linear representation and mutual linearity}

The rooted-forest representations express these observables
with a common denominator $\Delta=\sum_x\tau_x$.
Each term in $\Delta$ is the weight of a rooted spanning
tree. Trees excluding $a\to b$ contribute terms independent
of $q$, while trees containing it contribute terms
proportional to $q$. Thus, $\Delta=\Delta^0+\Delta^1q$.
Both coefficients are positive: trees rooted at $a$
exclude $a\to b$, and strong connectivity guarantees
a spanning tree containing this transition.

The same separation applies to the numerators of state
probabilities and cycle fluxes. Each term is the weight
of a rooted spanning tree or of a cycle together with
a forest rooted at its vertices, so $a\to b$ occurs
at most once. Edge currents, being fixed linear
combinations of cycle fluxes, also have numerators
affine in $q$. Consequently,
\begin{equation}\label{eq:rational_affine}
	\mathcal O(q)
	=\frac{u_{\mathcal O}^0+u_{\mathcal O}^1q}
	{\Delta^0+\Delta^1q},
\end{equation}
where all coefficients are independent of $q$.

This fractional-linear form in Eq.~\eqref{eq:rational_affine} has a simple geometric
interpretation. Define
\[
\begin{aligned}
	\mathcal O_0&:=\lim_{q\to0^+}\mathcal O(q)
	=\frac{u_{\mathcal O}^0}{\Delta^0},\\
	\mathcal O_\infty&:=\lim_{q\to\infty}\mathcal O(q)
	=\frac{u_{\mathcal O}^1}{\Delta^1}.
\end{aligned}
\]
Then
\begin{equation}
	\begin{aligned}
		\mathcal O(q)&=(1-\theta(q))\mathcal O_0
		+\theta(q)\mathcal O_\infty,\\
		\theta(q)&=\frac{\Delta^1q}{\Delta^0+\Delta^1q}.
	\end{aligned}
\end{equation}
The same interpolation parameter $\theta(q)$ applies to every
observable in the family. Since $\theta(q)$ increases strictly
from $0$ to $1$, each observable varies monotonically between
its two limiting values, or remains constant if they coincide.
The joint response therefore traces an open line segment
between the two limiting vectors.

Since $c$ contains $a\to b$, its flux numerator is
proportional to $q$, giving
\begin{equation}\label{eq:input_cycle_flux}
	w_c(q)=\frac{u_{w_c}^1q}{\Delta^0+\Delta^1q},
	\qquad u_{w_c}^1>0.
\end{equation}
This flux increases strictly with $q$. Eliminating $q$
between Eqs.~\eqref{eq:rational_affine}
and~\eqref{eq:input_cycle_flux} gives the exact affine relation
\begin{equation*}\label{eq:single_rate_affine}
	\mathcal O(q)
	=\lambda_{\mathcal O\leftarrow c}^0
	+\lambda_{\mathcal O\leftarrow c}^1w_c(q),
\end{equation*}
where
\begin{equation*}
	\begin{aligned}
		\lambda_{\mathcal O\leftarrow c}^0
		&=\frac{u_{\mathcal O}^0}{\Delta^0},\\
		\lambda_{\mathcal O\leftarrow c}^1
		&=\frac{u_{\mathcal O}^1\Delta^0
			-u_{\mathcal O}^0\Delta^1}{u_{w_c}^1\Delta^0}
		=\frac{\mathrm d\mathcal O/\mathrm dq}
		{\mathrm dw_c/\mathrm dq}.
	\end{aligned}
\end{equation*}
The intercept is the limiting value of $\mathcal O$ as
$q\to0^+$, while the slope measures its change per unit
change in $w_c$, analogous to the current-current
susceptibility in Ref.~\cite{harunari2024}.
Since both coefficients are independent of $q$, the affine
relation holds for finite changes in the controlled rate.

The cycle flux $w_c$ is not the only possible reference
observable. Any observable $\mathcal O_1$ in this family
that varies with $q$ can serve the same role: eliminating
$q$ gives
\begin{equation}\label{eq:pairwise_affine}
	\mathcal O_2(q)
	=\lambda_{\mathcal O_2\leftarrow\mathcal O_1}^0
	+\lambda_{\mathcal O_2\leftarrow\mathcal O_1}^1
	\mathcal O_1(q)
\end{equation}
for every other observable $\mathcal O_2$, where
\begin{equation}
	\begin{aligned}
		\lambda_{\mathcal O_2\leftarrow\mathcal O_1}^0
		&=
		\frac{u_{\mathcal O_2}^0u_{\mathcal O_1}^1
			-u_{\mathcal O_2}^1u_{\mathcal O_1}^0}
		{u_{\mathcal O_1}^1\Delta^0
			-u_{\mathcal O_1}^0\Delta^1},\\
		\lambda_{\mathcal O_2\leftarrow\mathcal O_1}^1
		&=
		\frac{u_{\mathcal O_2}^1\Delta^0
			-u_{\mathcal O_2}^0\Delta^1}
		{u_{\mathcal O_1}^1\Delta^0
			-u_{\mathcal O_1}^0\Delta^1}
		=\frac{\mathrm d\mathcal O_2/\mathrm dq}
		{\mathrm d\mathcal O_1/\mathrm dq}.
	\end{aligned}
\end{equation}
The common denominator in these coefficients is nonzero
precisely when $\mathcal O_1$ is nonconstant. Thus, although
the observables depend nonlinearly on the controlled rate,
they are affinely related to one another, and any nonconstant
observable determines the response of the entire family.


The response of a cycle flux depends on the position of
the cycle relative to the controlled transition $a\to b$.
Cycles containing this transition have numerators
proportional to $q$, so their fluxes increase strictly
with $q$ and their pairwise ratios remain constant. If a cycle visits $a$ but leaves along a different edge, its numerator is independent of $q$: neither the cycle
nor the forest can contain $a\to b$, since $a$ is a forest root and has no outgoing forest edge. Its flux therefore decreases strictly with $q$. For cycles that do not visit $a$, the controlled transition may occur in the forest. Their fluxes may increase, decrease, or remain constant, depending on the fixed rates.

For stationary edge currents, the affine coefficients
obtained by Harunari \textit{et al.}~\cite{harunari2024}
are independent of both forward and backward rates
of the non-bridge input edge. Thus, varying either rate
gives the same slope relating an output current to the
input current. For cycle fluxes, this invariance need not hold.
Varying $q_{ab}$ or $q_{ba}$ can give different slopes
relating $w_{c_2}$ to $w_{c_1}$, provided both transitions
are allowed and $w_{c_1}$ is nonconstant under each
perturbation. Appendix~\ref{app:asymmetry} gives an
explicit example.

The affine relations extend to fixed linear combinations
of cycle fluxes, edge currents, and state probabilities,
provided the reference observable is nonconstant.
They therefore recover the single-rate mutual linearity
for state observables and additive transition-counting
observables established by Bebon and Speck~\cite{bebon2026}.
Cycle-completion counts depend on the order of transitions
and are not, in general, additive transition counts,
yet their stationary mean rates satisfy the same
response relations.

\subsection{Functional fluxes and two-point calibration}

Cycle fluxes can be combined to describe biochemical
functions involving several cycles. We define a functional flux as a fixed linear combination
of cycle fluxes,
\[
F_\alpha(q)=\sum_{c\in\mathcal C_\infty}d_{\alpha c}w_c(q),
\]
where the weights $d_{\alpha c}$ specify the contribution
of each cycle to the function of interest and are independent
of $q$. For example, summing the fluxes of cycles with the
same function gives their combined activity, while weighting
each flux by a fixed work output gives the corresponding power.

If $F_\alpha$ is nonconstant, any other functional flux $G$
satisfies
\[
G(q)=b+\lambda F_\alpha(q),
\]
with $b$ and $\lambda$ independent of $q$. Wherever $F_\alpha\ne0$, the ratio
\begin{equation}
	\frac{G}{F_\alpha}=\lambda+\frac{b}{F_\alpha}
\end{equation}
is constant if $b=0$ and otherwise varies monotonically
with $F_\alpha$ on each interval.

More generally, the affine relations allow any nonconstant
observable to serve as a reference for predicting another,
providing a two-point calibration procedure.
Let $F$ and $G$ be any two observables covered by these
relations, with $F$ nonconstant in $q$. Their stationary values at two distinct control rates
$q^{(1)}$ and $q^{(2)}$ determine
\begin{equation}
	\begin{aligned}
		\lambda
		&=\frac{G(q^{(2)})-G(q^{(1)})}
		{F(q^{(2)})-F(q^{(1)})},\\
		b&=G(q^{(1)})-\lambda F(q^{(1)}).
	\end{aligned}
\end{equation}
Once calibrated, the relation $G=b+\lambda F$ predicts
$G$ from measurements of $F$ at other control rates,
without requiring knowledge of the remaining transition
rates. Thus, an accessible observable can serve as a
proxy for one that is harder to measure. 

\subsection{Common scaling of cycle fluxes across a single bridge}
\label{subsec:bridge_scaling}

A stronger proportionality relation holds when two irreducible
modules are connected by a single bidirectional bridge:
under a single-rate perturbation in one module, all cycle fluxes
in the other share a common multiplicative factor.

Consider a finite irreducible network with state space
$\mathcal X=A\sqcup B$, where the two modules are internally
irreducible and connected only through a bidirectional bridge
$a\leftrightarrow b$, with $a\in A$ and $b\in B$. Let the bridge rates be $r=q_{ab}>0$ and $s=q_{ba}>0$.
We vary a single transition rate $q$ within $A$, keeping all other off-diagonal rates fixed. Denote the stationary probability of module $B$ by $P_B=\sum_{x\in B}\pi_x$. Let $Q^A$ and $Q^B$ be the transition-rate matrices of the isolated
modules, with stationary distributions $\pi^A$ and $\pi^B$.

As in the bridge analysis of Harunari \textit{et al.}
\cite{harunari2024}, the vanishing stationary bridge current
implies that the conditional stationary distribution in each
module equals that of the isolated module. Hence
\[
\begin{aligned}
\pi_x&=(1-P_B)\pi_x^A\quad(x\in A),\\
\pi_x&=P_B\pi_x^B\quad(x\in B),
\end{aligned}
\]
where
\begin{equation}\label{eq:P_B}
	P_B(q)=\frac{r\pi_a^A(q)}
	{r\pi_a^A(q)+s\pi_b^B}.
\end{equation}
We now show that the same factor $P_B(q)$ also governs
the cycle fluxes within $B$.

For the isolated modules, write
\[
\Delta^A(q)=\sum_{x\in A}\tau_x^A(q),
\qquad
\Delta^B=\sum_{y\in B}\tau_y^B,
\]
where $\tau_x^A$ and $\tau_y^B$ are the spanning-tree
polynomials of the isolated modules $A$ and $B$,
rooted at $x$ and $y$, respectively.

A spanning tree of the full network rooted at $x\in A$
consists of a spanning tree of $A$ rooted at $x$,
a spanning tree of $B$ rooted at $b$, and the bridge
transition $b\to a$, whose rate is $s$. Therefore
\[
\tau_x(q)=s\tau_b^B\tau_x^A(q),\qquad x\in A.
\]
Similarly, for a root $y\in B$,
\[
\tau_y(q)=r\tau_a^A(q)\tau_y^B,\qquad y\in B.
\]
Summing over all possible roots gives
\begin{equation}\label{eq:bridge_denominator}
	\Delta(q)=s\tau_b^B\Delta^A(q)
	+r\tau_a^A(q)\Delta^B.
\end{equation}
For a directed cycle $c\subset B$, every spanning forest
rooted at the vertices of $c$ consists of a spanning tree
of $A$ rooted at $a$, the bridge transition $a\to b$,
and a spanning forest of $B$ rooted at the vertices of $c$.
The cycle itself lies entirely in $B$. Hence its flux
numerator factors as
\begin{equation}\label{eq:bridge_numerator}
	N_c(q)=r\tau_a^A(q)N_c^B,
\end{equation}
where
\[
N_c^B
:=\left(\prod_{k=1}^{s}q_{i_k i_{k+1}}\right)\tau_{V(c)}^B,
\quad c=(i_1,\dots,i_s),\ \ i_{s+1}=i_1,
\]
and $\tau_{V(c)}^B$ is the spanning-forest polynomial
of the isolated module $B$ with root set $V(c)$.
The cycle flux for the Markov process generated by $Q^B$
on the isolated module $B$ is
\[
w_c^B=\frac{N_c^B}{\Delta^B}.
\] 
Using Eq.~\eqref{eq:bridge_denominator} and the
isolated-module identities
$\pi_a^A(q)=\tau_a^A(q)/\Delta^A(q)$ and
$\pi_b^B=\tau_b^B/\Delta^B$, we obtain
\[
\begin{aligned}
	\frac{r\tau_a^A(q)\Delta^B}{\Delta(q)}
	&=\frac{r\tau_a^A(q)\Delta^B}
	{s\tau_b^B\Delta^A(q)+r\tau_a^A(q)\Delta^B}\\
	&=\frac{r\pi_a^A(q)}
	{s\pi_b^B+r\pi_a^A(q)}
	=P_B(q),
\end{aligned}
\]
where the last equality is Eq.~\eqref{eq:P_B}.

Dividing Eq.~\eqref{eq:bridge_numerator}
by the full normalization gives
\begin{equation}\label{eq:bridge_cycle_scaling}
	w_c(q)
	=\frac{r\tau_a^A(q)\Delta^B}{\Delta(q)}w_c^B
	=P_B(q)w_c^B.
\end{equation}
Thus, perturbing a rate in $A$ changes every cycle flux
in $B$ solely through the module occupancy $P_B(q)$,
leaving their ratios unchanged.

The same scaling holds for net cycle fluxes. Writing
$j_c=w_c-w_{c^-}$, Eq.~\eqref{eq:bridge_cycle_scaling} gives
\[
j_c(q)=P_B(q)j_c^B.
\]
If the isolated module $B$ satisfies detailed balance,
perturbations in $A$ rescale its forward and reverse
cycle fluxes equally. They can therefore change how
frequently cycles are completed in $B$ without altering
their relative fluxes or inducing net circulation.

The same scaling holds when two internally irreducible
modules $\widetilde A$ and $B$ are joined at a single
shared vertex $b$. Suppose the perturbed transition lies
within $\widetilde A$. For a cycle $c\subset B$, each
spanning forest of the full network rooted at $V(c)$
consists of a spanning tree of $\widetilde A$ rooted
at $b$ and a spanning forest of $B$ rooted at $V(c)$.
The corresponding tree and forest factorizations give
\begin{equation}\label{eq:cut_vertex_scaling}
	\begin{aligned}
		w_c(q)&=\alpha_B(q)w_c^B,\qquad c\subset B,\\
		\alpha_B(q)
		&=\frac{\tau_b^{\widetilde A}(q)\Delta^B}{\Delta(q)}
		=\frac{\pi_b(q)}{\pi_b^B}.
	\end{aligned}
\end{equation}
Here $w_c^B$ and $\pi_b^B$ are the cycle flux and stationary
probability for the isolated process on $B$, whereas
$\pi_b(q)$ is the stationary probability of the shared
vertex in the full network.

\begin{figure*}[t]
	\centering
	\includegraphics[width=0.88\textwidth]{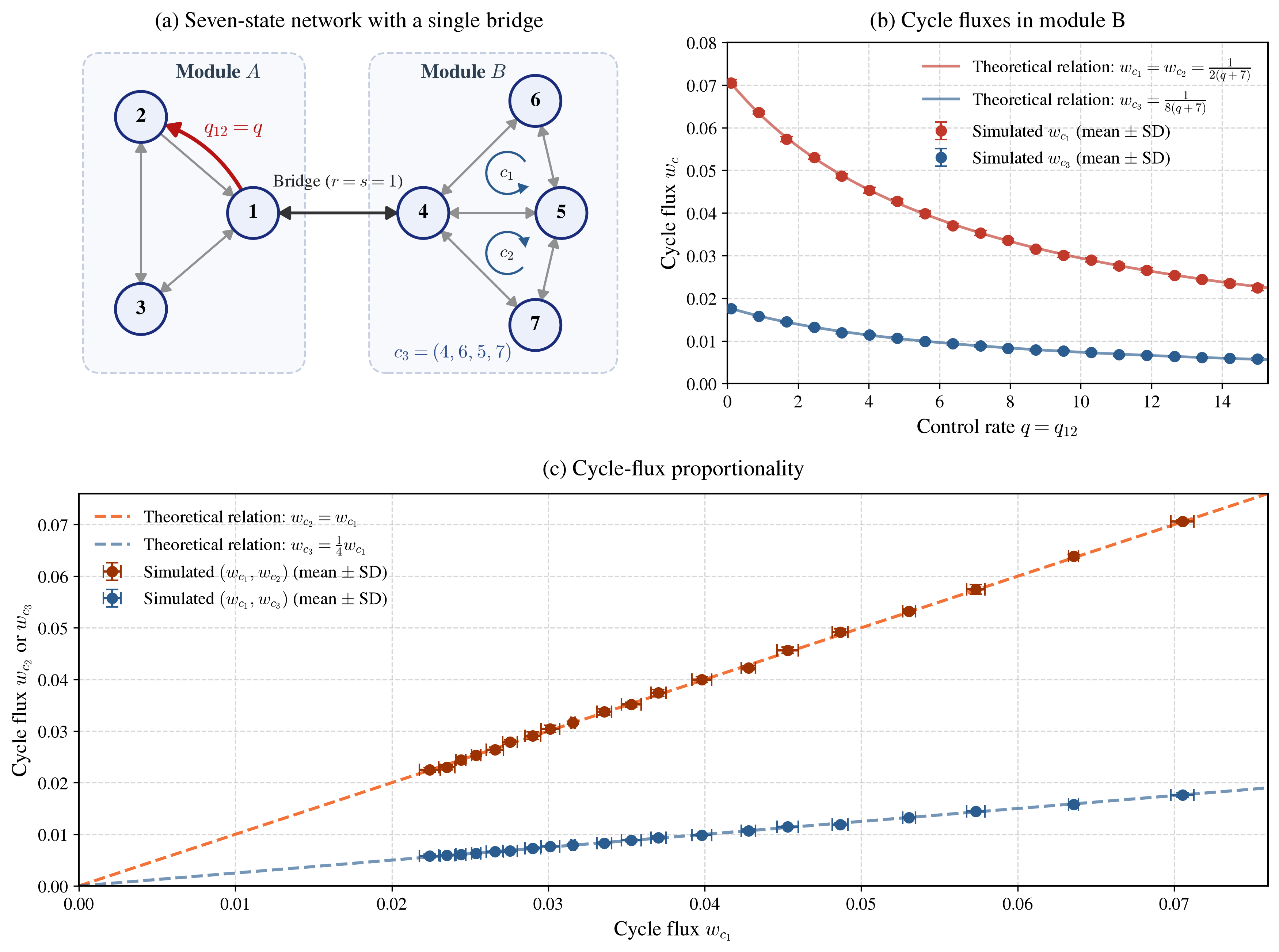}
	\caption{Common scaling of cycle fluxes across a single bridge.
			(a) Seven-state network with the controlled transition $q_{12}=q$.
			(b) Cycle-flux responses in module $B$ for $q_{45}=2$.
			(c) Proportionality relations among the cycle fluxes.
		Lines show analytical results; circles and error bars
		show means and $\pm1$ standard deviation over five
		independent simulated trajectories.}
	\label{fig:bridge_cycle_scaling}
\end{figure*}

To illustrate the common scaling, we consider the seven-state
network in Fig.~\ref{fig:bridge_cycle_scaling},
where $A=\{1,2,3\}$ and $B=\{4,5,6,7\}$ are connected by
the bidirectional bridge $1\leftrightarrow4$.
We set $r=s=1$, vary only $q_{12}=q>0$, and fix all other
rates in $A$ to one. We examine the responses of three cycles
in the unperturbed module $B$:
\[
\begin{gathered}
c_1=(4,5,6),\qquad c_2=(4,5,7),\\
c_3=(4,6,5,7).
\end{gathered}
\]

First, set $q_{45}=2$ and all other allowed transition rates
in $B$ to one. The isolated module $B$ has cycle fluxes
\[
(w_{c_1}^B,w_{c_2}^B,w_{c_3}^B)
=\left(\frac1{10},\frac1{10},\frac1{40}\right).
\]
Since $\pi_1^A(q)=1/(q+2)$ and $\pi_4^B=1/5$,
Eq.~\eqref{eq:P_B} gives $P_B(q)=5/(q+7)$.
The cycle fluxes in the full network are therefore
\begin{equation}\label{eq:bridge_example}
\begin{aligned}
w_{c_1}(q)=w_{c_2}(q)&=\frac{1}{2(q+7)},\\
w_{c_3}(q)&=\frac{1}{8(q+7)}.
\end{aligned}
\end{equation}
All three decrease with $q$, while their ratios remain fixed:
\[
\frac{w_{c_2}}{w_{c_1}}=1,
\qquad
\frac{w_{c_3}}{w_{c_1}}=\frac14.
\]

For comparison, set all allowed transition rates in $B$
to one, so that the isolated module satisfies detailed balance.
Then
\[
(w_{c_1}^B,w_{c_2}^B,w_{c_3}^B)
=\left(\frac1{16},\frac1{16},\frac1{32}\right),
\qquad \pi_4^B=\frac14.
\]
In this case, $P_B(q)=4/(q+6)$, giving
\[
\begin{aligned}
w_{c_1}(q)=w_{c_2}(q)&=\frac{1}{4(q+6)},\\
w_{c_3}(q)&=\frac{1}{8(q+6)}.
\end{aligned}
\]
The directed cycle fluxes remain positive and decrease
with $q$, while all net cycle fluxes in $B$ remain zero.

Figure~\ref{fig:bridge_cycle_scaling} compares the theoretical results
with cycle fluxes estimated by loop erasure from simulated
trajectories of the full seven-state Markov chain.
We simulate $20$ values of $q$ in $[0.1,15]$, with five
independent trajectories at each value. Each trajectory
contains $2\times10^4$ burn-in jumps followed by
$5\times10^5$ measured jumps. Cycle fluxes are estimated
by dividing the cycle counts by the elapsed measurement time.
Across the sampled values of $q$, the maximum relative
deviations of the mean estimated fluxes from the exact values
are $1.33\%$, $2.49\%$, and $2.49\%$ for $c_1$, $c_2$,
and $c_3$, respectively.

\section{Functional cycle fluxes in a biochemical model}
\label{sec:biochemical_model}

We apply the cycle-flux response relations to an adapted
kinetic model of T7 DNA polymerase, based on the two-branch
proofreading scheme in Fig.~1C of Banerjee \textit{et al.}
\cite{Banerjee2017}.
The scheme describes the competition between continued
synthesis at the polymerase site and strand transfer to the
$3'\to 5'$ exonuclease site for proofreading. This kinetic
competition plays an important role in replication fidelity
\cite{Hoekstra2017,Dangerfield2023}.
To study how productive and proofreading cycle fluxes
respond to changes in nucleotide concentrations, we
distinguish nucleotide binding from chemical incorporation
\cite{Dangerfield2021,Dangerfield2022}, so that the binding
rates depend explicitly on nucleotide concentrations.
We also separate hydrolytic excision from subsequent strand
return. To describe repeated turnover in steady state, we
replace the terminal product-formation steps by effective
transitions back to a common reference state. 

\begin{figure*}[t]
	\centering
	\includegraphics[width=0.85\textwidth]{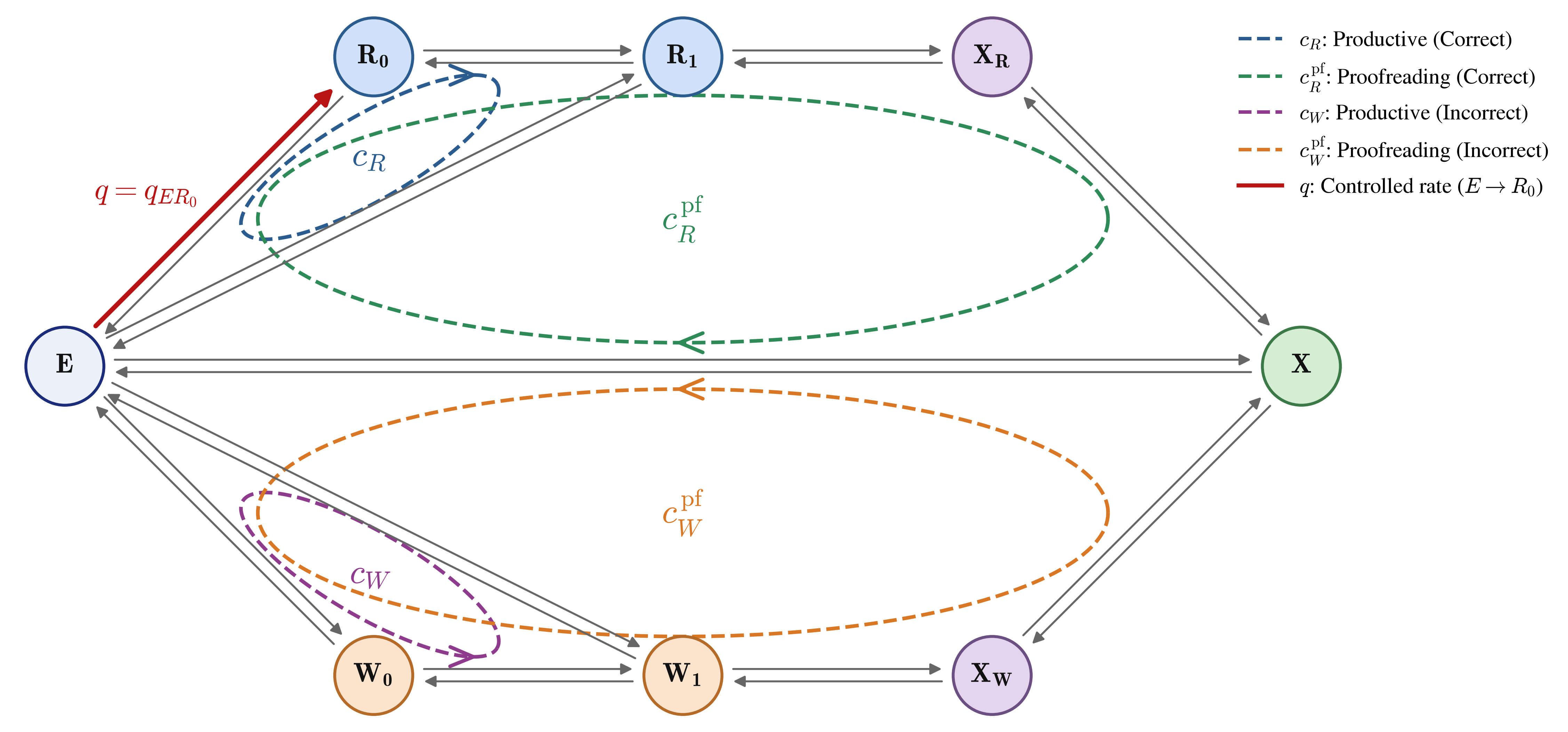}
	\caption{Adapted kinetic network for nucleotide incorporation
		and exonuclease proofreading by T7 DNA polymerase,
		based on Fig.~1C of Ref.~\cite{Banerjee2017}.
		The $R$ and $W$ branches represent correct and incorrect
		nucleotides, respectively. The network separates binding
		from incorporation and excision from strand return,
		and includes effective turnover transitions to $E$.}
	\label{fig:network}
\end{figure*}

The resulting eight-state network (Fig.~\ref{fig:network})
has state space
\[
\mathcal X=\{E,R_0,R_1,W_0,W_1,X_R,X_W,X\}.
\]
Here $E$ is the enzyme--DNA complex with the primer terminus
at the polymerase site, ready to bind an incoming nucleotide.
For $\alpha\in\{R,W\}$, denoting the correct and incorrect
nucleotide branches, respectively, $\alpha_0$ represents
the complex with a bound nucleotide before chemical
incorporation. The state $\alpha_1$ represents the complex
after incorporation, with the primer terminus still at
the polymerase site. In $X_\alpha$, the primer $3'$ end
has transferred to the exonuclease site, but the terminal
nucleotide has not yet been excised. After excision,
the two branches are merged into a common state $X$,
with the shortened primer still at the exonuclease site
before transfer back to the polymerase site.
Thus, $\alpha_1$ and $X_\alpha$ correspond to
$E\alpha$ and $E\alpha^*$ in Fig.~1C of
Ref.~\cite{Banerjee2017}, respectively. Conformational changes and other unresolved
steps are represented by effective transition rates.

On each branch, $E\rightleftarrows\alpha_0$ describes
nucleotide binding and dissociation, while
$\alpha_0\rightleftarrows\alpha_1$ describes incorporation
and pyrophosphorolysis. The transitions
$\alpha_1\rightleftarrows X_\alpha$ and
$X\rightleftarrows E$ describe strand transfer between
the polymerase and exonuclease sites, and
$X_\alpha\to X$ represents hydrolytic excision.
The effective turnover step $\alpha_1\to E$ represents
retention of the incorporated nucleotide and progression
to the next round of synthesis.

Configurations at different replication positions are
identified with the same effective state, assuming that
transition rates are independent of primer length and
unresolved sequence history. All displayed transitions
have positive rates in both directions; the reverse
reactions for hydrolytic excision and effective turnover
are included as modeling assumptions.

We consider four directed simple cycles:
\[
\begin{aligned}
	c_R &= (E,R_0,R_1),\\
	c_W &= (E,W_0,W_1),\\
	c_R^{\mathrm{pf}} &= (E,R_0,R_1,X_R,X),\\
	c_W^{\mathrm{pf}} &= (E,W_0,W_1,X_W,X).
\end{aligned}
\]

Within this adapted network, the cycles $c_R$ and $c_W$
represent incorporation and retention of correct and incorrect
nucleotides, respectively, with a net primer extension of
one nucleotide. The cycles $c_R^{\mathrm{pf}}$ and
$c_W^{\mathrm{pf}}$ represent incorporation followed by
excision and return to the polymerase site, with no net
extension. Excision of correctly incorporated nucleotides
has also been observed during T7 DNA synthesis
\cite{Singh2020}. Each $w_c$ gives the stationary completion rate of the
corresponding directed cycle.

Consider varying the correct-nucleotide concentration
$[\mathrm{dNTP}_R]$ under an idealized protocol that modifies only
the binding rate
\[
q=q_{ER_0}=k_{\mathrm{on},R}[\mathrm{dNTP}_R],
\]
holding all other effective rates fixed and neglecting secondary
concentration effects on downstream steps. The rooted-forest
representations give
\[
\begin{aligned}
w_{c_R}(q)&=\frac{Aq}{\Delta^0+\Delta^1q},\\
w_{c_R^{\mathrm{pf}}}(q)&=\frac{A^{\mathrm{pf}}q}{\Delta^0+\Delta^1q},\\
w_{c_W^{\mathrm{pf}}}(q)&=\frac{B}{\Delta^0+\Delta^1q},
\end{aligned}
\]
with $A,A^{\mathrm{pf}},B,\Delta^0,\Delta^1>0$ independent of $q$.
Since $c_R^{\mathrm{pf}}$ and $c_R$ share the controlled edge
$E\to R_0$, their ratio is invariant:
\[
\frac{w_{c_R^{\mathrm{pf}}}(q)}{w_{c_R}(q)}
=\frac{A^{\mathrm{pf}}}{A}.
\]
Eliminating $q$ between $w_{c_R}(q)$ and
$w_{c_W^{\mathrm{pf}}}(q)$ gives the affine relation
\[
\begin{gathered}
w_{c_W^{\mathrm{pf}}} = b + \lambda w_{c_R},\\
b = \frac{B}{\Delta^0} > 0, \qquad
\lambda = -\frac{B\Delta^1}{A\Delta^0} < 0.
\end{gathered}
\]
Here $b$ is the incorrect-branch proofreading cycle flux
in the limit $q\to0^+$. The negative slope reflects competition
between the two binding transitions leaving $E$:
increasing $q$ raises $w_{c_R}$, while
$w_{c_W^{\mathrm{pf}}}$ decreases because its numerator
remains fixed and the common denominator increases.

\begin{figure*}[t]
	\centering
	\includegraphics[width=0.85\textwidth]{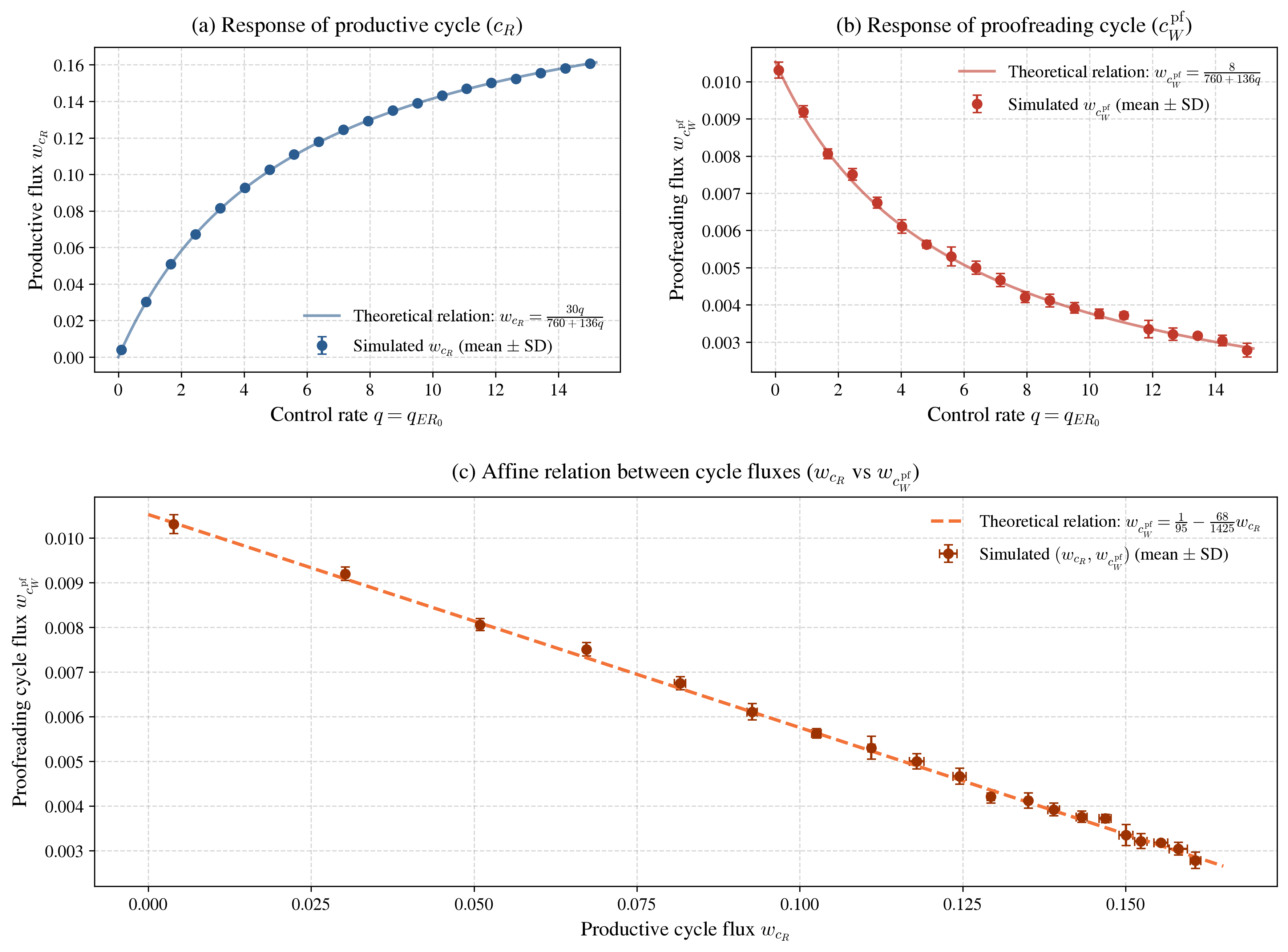}
		\caption{Functional cycle fluxes under single-rate control
			$q=q_{ER_0}$, with all other allowed transition rates
			set to one. Lines show the analytical results in
			Eqs.~\eqref{eq:t7_fluxes} and~\eqref{eq:t7_affine_relation};
			circles and error bars show means and $\pm1$ standard
			deviation over five independent simulated trajectories, each containing $5\times10^5$
			measured jumps, at each of $20$ values of $q\in[0.1,15]$.}
	\label{fig:simulation}
\end{figure*}

To illustrate the response relations, we set all unperturbed
rates to one; these values are not intended to reproduce
measured T7 kinetics. This yields
\begin{equation}\label{eq:t7_fluxes}
\begin{aligned}
\Delta(q)&=760+136q,\\
w_{c_R}(q)&=\frac{30q}{760+136q},\\
w_{c_W^{\mathrm{pf}}}(q)&=\frac{8}{760+136q},
\end{aligned}
\end{equation}
and hence
\begin{equation}\label{eq:t7_affine_relation}
w_{c_W^{\mathrm{pf}}}
=\frac{1}{95}-\frac{68}{1425}w_{c_R}.
\end{equation}
Figure~\ref{fig:simulation} compares these exact expressions with
loop-erased cycle fluxes from simulated trajectories. The simulation results agree with the fractional-linear and affine relations within the sampling error.

We also consider independent variations of
$q_R:=q_{ER_0}$ and $q_W:=q_{EW_0}$.
Because both controlled transitions leave $E$, neither
a spanning-tree term nor a cycle-plus-rooted-forest term
can contain both. Hence
\[
\Delta(q_R,q_W)=\Delta^0+\Delta^Rq_R+\Delta^Wq_W.
\]
The four cycle fluxes have the form
\[
\begin{aligned}
	w_{c_R}&=\frac{A_Rq_R}{\Delta},
	&w_{c_R^{\mathrm{pf}}}&=\frac{A_R^{\mathrm{pf}}q_R}{\Delta},\\
	w_{c_W}&=\frac{A_Wq_W}{\Delta},
	&w_{c_W^{\mathrm{pf}}}&=\frac{A_W^{\mathrm{pf}}q_W}{\Delta},
\end{aligned}
\]
with positive coefficients independent of $(q_R,q_W)$.
Thus each proofreading cycle flux is proportional to
the corresponding productive cycle flux.
Since $\Delta^0>0$, the pair $(w_{c_R},w_{c_W})$
has a two-dimensional affine hull.
The joint response of the four cycle fluxes therefore has affine dimension two, illustrating how transitions leaving the same state constrain the response dimension, as discussed more generally in Section~\ref{sec:multilinearity}.

\section{Multiple-rate controls and affine geometry}
\label{sec:multilinearity}

An external control, such as temperature, membrane voltage,
or ligand concentration, can affect several transition rates
simultaneously. For stationary edge currents, Dal Cengio
\textit{et al.} \cite{dalcengio2025} considered an admissible
set $\mathcal I$ of $n$ input edges, whose removal leaves
the network connected. Both forward and backward rates
along these edges may be varied. They showed that every
stationary edge current satisfies
\begin{equation}\label{eq:edge_mml_recall}
	J_e(\boldsymbol q_{\mathcal I})
	=J_e^{\setminus\mathcal I}
	+\sum_{i\in\mathcal I}
	\lambda_{e\leftarrow i}^{\mathcal I}
	J_i(\boldsymbol q_{\mathcal I}),
\end{equation}
where $J_e^{\setminus\mathcal I}$ is the stationary current
after removing the input edges, and all coefficients are
independent of $\boldsymbol q_{\mathcal I}$.
Thus, the joint edge-current response lies in an affine
subspace of dimension at most $n$.
When $n$ equals the cyclomatic number $n_c$, the remaining
graph is a spanning tree, and this relation reduces to the
cycle decomposition implied by Kirchhoff's current law.

We now consider cycle fluxes under simultaneous perturbations
of $n$ directed transition rates, where $n$ counts individual
rates rather than bidirectional edges.
The joint cycle-flux response need not lie in an affine
subspace of dimension at most $n$. We derive a general
upper bound on its affine dimension and show how network
structure and the choice of controlled rates can reduce it.
The affine dimension of the cycle-flux response can exceed
that of the edge-current response under the same perturbations.

For a nonempty set $S\subseteq\mathbb R^m$, its affine hull
$\operatorname{aff}(S)$ is the smallest affine subspace
containing $S$. Its dimension is
\[
\dim\operatorname{aff}(S)
=\dim\operatorname{span}\{v-v_0:v\in S\},
\qquad v_0\in S.
\]

For a finite family of observables
$\boldsymbol{\mathcal O}=(\mathcal O_1,\dots,\mathcal O_m)$,
define its joint response set over a parameter domain $\Theta$ by
\[
\mathscr R_{\boldsymbol{\mathcal O}}(\Theta)
:=\{\boldsymbol{\mathcal O}(\boldsymbol\theta):
\boldsymbol\theta\in\Theta\}
\subseteq\mathbb R^m.
\]
We collect all directed cycle fluxes, edge currents, and
state probabilities into the vector
\[
\boldsymbol{\mathcal O}_{\mathrm{all}}
:=
\left(
(w_c)_{c\in\mathcal C_\infty},
(J_e)_{e\in\mathcal E},
(\pi_x)_{x\in\mathcal X}
\right).
\]

\subsection{Uniform scaling of outgoing rates}
\label{sec:vertex_scaling}

State-energy perturbations in biochemical energy-landscape
models motivate a coupled perturbation in which all rates
leaving one state are rescaled by a common factor
\cite{mallory2020}. We study this rate-scaling protocol
directly, without imposing a thermodynamic parametrization
on the transition rates.

For a state $m\in\mathcal X$ and a factor $\kappa>0$,
define
\begin{equation}\label{eq:vertex_scaling_def}
	\begin{aligned}
		q_{mj}(\kappa)&=\kappa q_{mj}, &&j\ne m,\\
		q_{ij}(\kappa)&=q_{ij}, &&i\ne m,\ j\ne i,
	\end{aligned}
\end{equation}
where $q_{ij}$ denotes the rate at $\kappa=1$, and
the diagonal entries are adjusted to preserve zero
row sums.

Each term in a cycle-flux numerator contains exactly one
outgoing edge from $m$, so every cycle-flux numerator
is multiplied by $\kappa$.

A spanning tree rooted at $m$ contains no outgoing edge
from $m$, whereas a tree rooted at any other state contains
exactly one. Hence
\begin{equation}\label{eq:vertex_scaling_denominator}
	\Delta(\kappa)=\Delta^0+\Delta^1\kappa,
	\qquad
	\Delta^0=\tau_m,\quad
	\Delta^1=\sum_{x\ne m}\tau_x,
\end{equation}
where the tree polynomials are evaluated at $\kappa=1$.
Every cycle flux therefore has the form
\begin{equation}\label{eq:vertex_scaling_flux}
	w_c(\kappa)
	=\frac{u_{w_c}^1\kappa}{\Delta^0+\Delta^1\kappa},
\end{equation}
where $u_{w_c}^1$ is its numerator at $\kappa=1$.

The common denominator ensures that all cycle-flux ratios
remain unchanged. Edge currents and state probabilities
also have numerators affine in $\kappa$ and denominator
$\Delta(\kappa)$. Thus, for any positive-flux cycle $c$
and any observable $\mathcal O$ in this family,
\begin{equation}\label{eq:thm_vertex_scaling}
	\mathcal O(\kappa)=\lambda_{\mathcal O\leftarrow c}^0
	+\lambda_{\mathcal O\leftarrow c}^1w_c(\kappa),
\end{equation}
with coefficients independent of $\kappa$. The intercept is zero for all cycle fluxes, edge currents,
and probabilities $\pi_x$ with $x\ne m$, while it equals
one for $\pi_m$. Since $w_c$ varies with $\kappa$, the joint response of the full observable family lies on a one-dimensional affine line:
\begin{equation}\label{eq:vertex_scaling_dim}
  \dim\operatorname{aff}\mathscr R_{\boldsymbol{\mathcal O}_{\mathrm{all}}}(\Theta_\kappa)=1,
  \qquad \Theta_\kappa=(0,\infty).
\end{equation}

The same argument applies when outgoing rates from
distinct states $m_1,\ldots,m_r$ are independently scaled
by factors $\kappa_1,\ldots,\kappa_r>0$.
Every cycle-flux numerator is multiplied by
$\prod_{\ell=1}^r\kappa_\ell$, while
\[
\Delta(\kappa_1,\ldots,\kappa_r)
=\sum_{y\in\mathcal X}\tau_y(1)
\prod_{\ell:\,m_\ell\ne y}\kappa_\ell,
\]
where $\tau_y(1)$ denotes the tree polynomial with all
scaling factors equal to one. All cycle fluxes and edge
currents therefore share a common scaling factor,
preserving their ratios. State probabilities need not
share this scaling, since the tree polynomial rooted at
a controlled state lacks its outgoing-rate factor.
The flux-ratio invariance is consistent with the result
of Ref.~\cite{mallory2020} for state-energy perturbations.

\subsection{Bidirectional perturbation on a single edge}\label{sec:bidirectional_perturbation}

We next vary the forward and backward rates of one bidirectional edge, $a\leftrightarrow b$. We focus on
the case where $a\to b$ belongs to a positive-flux cycle
$c$ of length at least three whose reverse $c^-$ also
has positive flux. Since $c$ and $c^-$ provide alternative
paths in both directions between $a$ and $b$, removing
the controlled edge preserves strong connectivity.

In this subsection, we exclude all two-step cycle fluxes from $\boldsymbol{\mathcal O}_{\mathrm{all}}$ and denote the remaining family by $\boldsymbol{\mathcal O}'_{\mathrm{all}}$.
Neither a rooted spanning tree nor a cycle of length at
least three together with its rooted forest can contain
both $a\to b$ and $b\to a$.
Hence the common denominator and the numerators of all
observables in $\boldsymbol{\mathcal O}'_{\mathrm{all}}$ have the form
\begin{equation}\label{eq:bidirectional_expansions}
	\begin{aligned}
		\Delta
		&=\Delta^0+\Delta^1q_{ab}+\Delta^2q_{ba},\\
		N_{\mathcal O}
		&=u_{\mathcal O}^0+u_{\mathcal O}^1q_{ab}
		+u_{\mathcal O}^2q_{ba}.
	\end{aligned}
\end{equation}
All coefficients are independent of the two controlled rates.
Strong connectivity of the network before and after removing
the controlled edge ensures $\Delta^0,\Delta^1,\Delta^2>0$.

For the two opposite cycles, the numerators are proportional to their respective controlled rates:
\[
  w_c=\frac{u_{w_c}^1q_{ab}}{\Delta},\qquad
  w_{c^-}=\frac{u_{w_{c^-}}^2q_{ba}}{\Delta},
  \qquad u_{w_c}^1,u_{w_{c^-}}^2>0.
\]
It follows that every observable $\mathcal{O}$ in the family satisfies
\begin{equation}\label{eq:bidirectional_affine_relation}
\begin{aligned}
\mathcal O(q_{ab},q_{ba})
&=\lambda_{\mathcal O\leftarrow c^{\pm}}^0\\
&\quad+\lambda_{\mathcal O\leftarrow c^{\pm}}^1w_c(q_{ab},q_{ba})\\
&\quad+\lambda_{\mathcal O\leftarrow c^{\pm}}^2w_{c^-}(q_{ab},q_{ba}),
\end{aligned}
\end{equation}
with the coefficients $\lambda_{\mathcal O\leftarrow c^{\pm}}^0=\frac{u^0_{\mathcal O}}{\Delta^0}$, $
\lambda_{\mathcal O\leftarrow c^{\pm}}^1=\frac{u^1_{\mathcal O}\Delta^0-u^0_{\mathcal O}\Delta^1}{u_{w_c}^1\Delta^0}$, $
\lambda_{\mathcal O\leftarrow c^{\pm}}^2=\frac{u^2_{\mathcal O}\Delta^0-u^0_{\mathcal O}\Delta^2}{u_{w_{c^-}}^2\Delta^0}$ independent of the perturbed rates.

Multiplying any affine identity $A+B w_c+C w_{c^-}\equiv0$
by $\Delta$ and comparing the coefficients of
$1$, $q_{ab}$, and $q_{ba}$ gives $A=B=C=0$, since
$\Delta^0,u_{w_c}^1,u_{w_{c^-}}^2>0$.
Thus, $(w_c,w_{c^-})$ has affine dimension two.
Every observable in the family is an affine function
of this pair. Hence
\begin{equation}\label{eq:affine_plane}
	\dim\operatorname{aff}
	\mathscr R_{\boldsymbol{\mathcal O}'_{\mathrm{all}}}
	(\Theta_{a,b})=2,
	\qquad \Theta_{a,b}=(0,\infty)^2.
\end{equation}

A two-dimensional affine hull can also be obtained from cycles containing neither controlled transition, as shown in Appendix~\ref{app:asymmetry}.

\subsection{Mutual multilinearity for general $n$ perturbations}\label{sec:n_perturbations}

We now consider simultaneous perturbations of $n$ directed transition rates. Let $\mathcal I=\{e_1,\ldots,e_n\}$, with rates $\boldsymbol{q}_{\mathcal{I}}=(q_{e_1},\ldots,q_{e_n})$, and keep all other rates fixed. Write each observable
$\mathcal O\in\boldsymbol{\mathcal O}_{\mathrm{all}}$
as $\mathcal O=N_{\mathcal O}/\Delta$.
Each term in the tree and cycle-forest representations
contains any given transition at most once.
Thus, both $N_{\mathcal O}$ and $\Delta$ are polynomials
in which each controlled rate has degree at most one:
\begin{equation}\label{eq:multiaffine_expansions}
	\begin{aligned}
		N_{\mathcal O}(\boldsymbol q_{\mathcal I})
		&=\sum_{\mathcal J\subseteq\mathcal I}
		k_{\mathcal O}^{\mathcal J}
		\prod_{e\in\mathcal J}q_e,\\
		\Delta(\boldsymbol q_{\mathcal I})
		&=\sum_{\mathcal J\subseteq\mathcal I}
		\Delta^{\mathcal J}
		\prod_{e\in\mathcal J}q_e,
	\end{aligned}
\end{equation}
where all coefficients are independent of the controlled
rates.

These polynomials belong
to the real vector space with basis
\begin{equation}\label{eq:multiaffine_basis}
	\mathcal B
	=\left\{\prod_{e\in\mathcal J}q_e:
	\mathcal J\subseteq\mathcal I\right\},
\end{equation}
where the empty product equals one. This space has dimension
$2^n$. The denominator $\Delta$ and the numerators of any $2^n$
observables give $2^n+1$ polynomials, so they must be linearly dependent.
Dividing by $\Delta$ yields a nontrivial affine relation
\begin{equation}\label{eq:multilinearity_subspace}
	\Lambda_0+
	\sum_{j=1}^{2^n}\Lambda_{\mathcal O_j}
	\mathcal O_j(\boldsymbol q_{\mathcal I})=0,
\end{equation}
where the coefficients are independent of the perturbed
rates and at least one $\Lambda_{\mathcal O_j}$ is nonzero.
Consequently,
\begin{equation}\label{eq:multilinearity_dimension}
	\dim\operatorname{aff}
	\mathscr R_{\boldsymbol{\mathcal O}_{\mathrm{all}}}
	(\Theta_{\mathcal I})
	\leq 2^n-1,
	\qquad \Theta_{\mathcal I}=(0,\infty)^n.
\end{equation}

\begin{figure*}[t]
	\centering
	\includegraphics[width=0.98\textwidth]{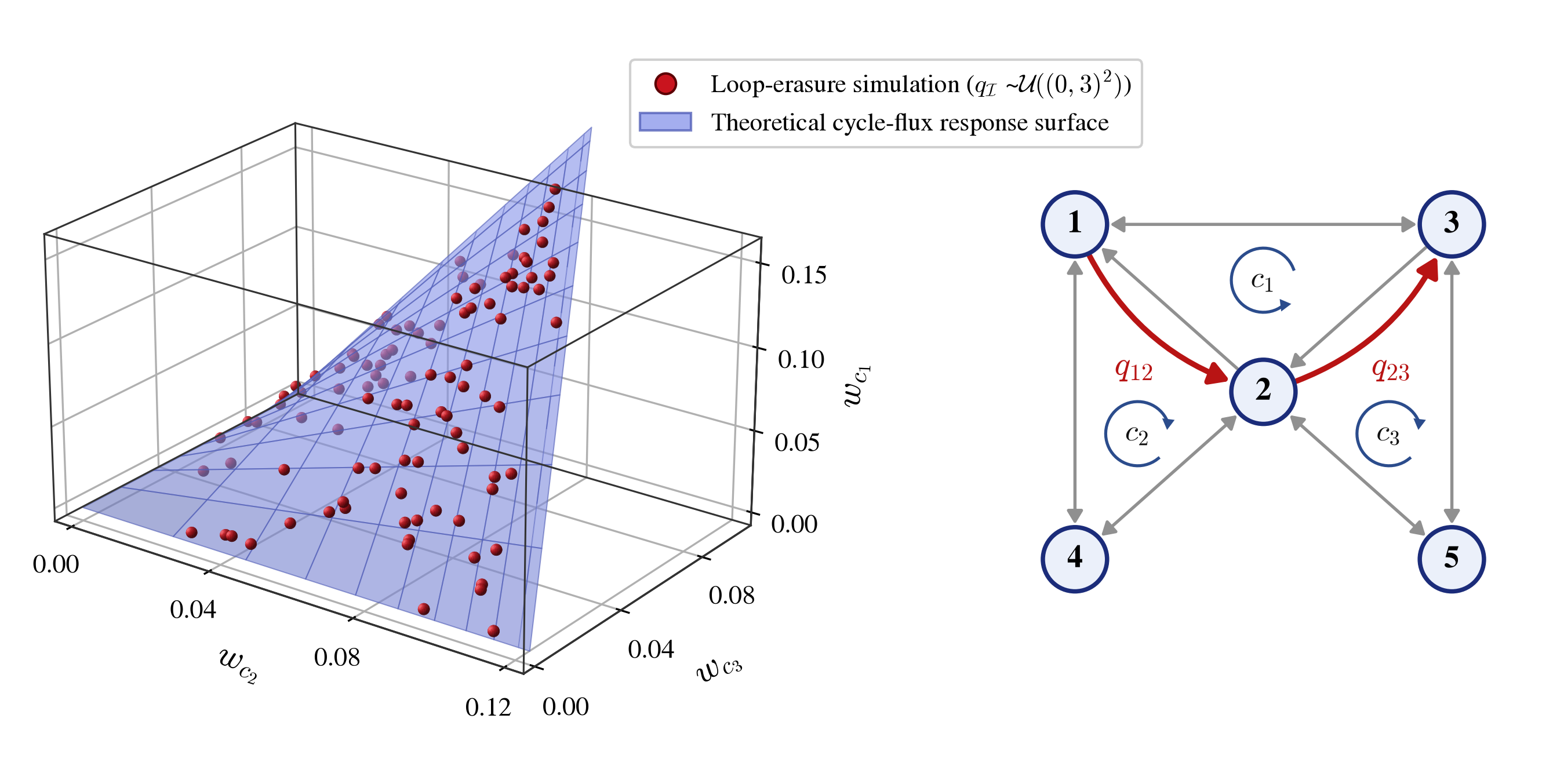}
	\caption{Two-rate perturbations yielding a three-dimensional
		affine hull.		(Left) Red spheres show estimates of the cycle fluxes $(w_{c_1},w_{c_2},w_{c_3})$ obtained by loop erasure	from simulated continuous-time trajectories.
		We sampled $100$ rate pairs $(q_{12},q_{23})$ uniformly
		from $(0,3)^2$, keeping all other allowed transition
		rates equal to one.
		The blue mesh shows the exact response surface.
		Although this surface is two-dimensional, its affine
		hull is three-dimensional.
		(Right) Five-state network with controlled transitions
		$q_{12}$ and $q_{23}$ (red arrows), and cycles
		$c_1=(1,2,3)$, $c_2=(1,2,4)$, and $c_3=(2,3,5)$.}
	\label{fig:appB_example}
\end{figure*}

The response is parametrized by $n$ rates, so its intrinsic
dimension is at most $n$, whereas its affine hull may have
a much larger dimension, bounded above by $2^n-1$.

The bound is attained for $n=2$, as illustrated by the
five-state network in Fig.~\ref{fig:appB_example}.
We vary $q_{12}$ and $q_{23}$ independently, keeping all
other allowed transition rates equal to one. For
$c_1=(1,2,3)$, $c_2=(1,2,4)$, and $c_3=(2,3,5)$,
the cycle fluxes are
\begin{equation}\label{eq:dimension_example_fluxes}
	\begin{aligned}
		\Delta&=6q_{12}q_{23}+23q_{12}+15q_{23}+61,\\
		w_{c_1}&=\frac{4q_{12}q_{23}}{\Delta},\\
		w_{c_2}&=\frac{5q_{12}}{\Delta},\\
		w_{c_3}&=\frac{2q_{12}q_{23}+3q_{23}}{\Delta}.
	\end{aligned}
\end{equation}
In the basis $(q_{12}q_{23},q_{12},q_{23},1)$, the
coefficient matrix of the three numerators and the
denominator satisfies
\[
\det
\begin{pmatrix}
	4&0&0&0\\
	0&5&0&0\\
	2&0&3&0\\
	6&23&15&61
\end{pmatrix}
=3660\ne0.
\]
The joint response of these three cycle fluxes therefore
has affine dimension three, attaining the bound for $n=2$.

This example also distinguishes cycle-flux responses
from edge-current responses. Removing the edges
$1\leftrightarrow2$ and $2\leftrightarrow3$ leaves
the network connected, so the edge-current response
under the same two-rate perturbation has affine
dimension at most two \cite{dalcengio2025}.
By contrast, the three cycle fluxes have affine
dimension three. Appendix~\ref{app:dimension} extends the directed
cycle-flux result to arbitrary positive unperturbed
rates. It also establishes a three-dimensional affine
hull for net cycle fluxes when all unperturbed rates
equal one.

The exact affine dimension can be computed from the
polynomial coefficients. For $m$ observables
$\mathcal O_1,\ldots,\mathcal O_m$, let $K$ be the
$(m+1)\times2^n$ matrix whose rows are the coefficient
vectors of $\Delta,N_{\mathcal O_1},\ldots,N_{\mathcal O_m}$
in the basis $\mathcal B$.

Since $\mathcal O_j=N_{\mathcal O_j}/\Delta$, an affine
relation
\[
\Lambda_0+\sum_{j=1}^m\Lambda_j\mathcal O_j=0
\]
corresponds to the polynomial identity
\[
\Lambda_0\Delta+\sum_{j=1}^m\Lambda_jN_{\mathcal O_j}=0,
\]
and hence to a linear dependency among the rows of $K$.
There are therefore $m+1-\operatorname{rank}K$
independent affine constraints on the response, giving
\begin{equation}
	\dim\operatorname{aff}
	\mathscr R_{(\mathcal O_1,\ldots,\mathcal O_m)}
	(\Theta_{\mathcal I})
	=\operatorname{rank}K-1.
\end{equation}

The dimension bound can be sharpened when controlled
transitions share a source vertex. Let $m_v$ be the number
of controlled transitions leaving vertex $v$.
Each tree or cycle-forest term contains at most one
outgoing edge from each vertex, so no monomial can contain
two controlled rates with the same source.

For each vertex $v$, a monomial therefore contains either
none of its controlled outgoing rates or exactly one of
them, giving $1+m_v$ choices. The total number of possible
monomials is consequently at most $\prod_v(1+m_v)$.
The coefficient matrix thus has rank at most this number,
yielding
\begin{equation}\label{eq:source_vertex_bound}
	\dim\operatorname{aff}
	\mathscr R_{\boldsymbol{\mathcal O}_{\mathrm{all}}}
	(\Theta_{\mathcal I})
	\leq\prod_v(1+m_v)-1.
\end{equation}
For example, if the only two controlled transitions
leave the same vertex, the product of their rates cannot
appear, reducing the bound from three to two.
More generally, if all $n$ controlled transitions leave
the same vertex, only the constant and individual-rate
terms can occur, so the affine dimension is at most $n$.


\section{Conclusion and discussion}\label{sec:conclusion}
Cycle descriptions connect stochastic network dynamics
with transport, reaction turnover, and competition between
pathways. Here we have established exact relations governing
how stationary cycle fluxes respond to finite changes in
transition rates. These relations link cycle fluxes, edge
currents, and state probabilities, and reveal how network
topology and the choice of controlled transitions constrain
their joint response. They extend the analysis of stationary
response to cycle observables that retain information about
the pathways traversed by stochastic trajectories.

The single-rate relations show that one nonconstant
observable is sufficient to describe the joint stationary
response, even though each observable depends nonlinearly
on the controlled rate. In networks joined by a single
bridge, perturbations can change the activity of an
unperturbed module without changing its internal
cycle-flux ratios. Under multiple-rate control, the
response depends on both the locations of the controlled
transitions and how their rates are varied. Independent
rate changes can redistribute activity among cycles,
whereas uniform scaling of outgoing rates at selected
states preserves all cycle-flux ratios. Thus, the control
protocol determines whether a perturbation changes
relative pathway activities or only their overall scale. The larger affine dimension attainable by cycle fluxes
also shows that affine constraints on the edge-current
response need not impose equally strong constraints
on individual cycle fluxes.

Which observables are experimentally accessible depends
on the measurement. In single-molecule enzyme kinetics,
for example, cycle completions may be directly resolved,
while intermediate-state populations or individual
transition currents can be harder to determine.
The affine relations allow any accessible nonconstant
observable to serve as a reference: once the coefficients
are calibrated, it can be used to infer other observables
under the same control protocol.

\begin{acknowledgments}
	The authors are supported by the National Natural Science Foundation of China (T2225001).
\end{acknowledgments}

\appendix

\section{Different slopes under forward and backward rate perturbations}
\label{app:asymmetry}

Consider the five-state network with bidirectional edges
\[
\begin{gathered}
\{1\leftrightarrow2,\,
1\leftrightarrow3,\,
1\leftrightarrow4,\,
2\leftrightarrow3,\\
2\leftrightarrow4,\,
3\leftrightarrow4,\,
2\leftrightarrow5,\,
3\leftrightarrow5\}.
\end{gathered}
\]
We examine the cycle fluxes of
$c_1=(1,2,3)$ and $c_2=(1,2,4)$ under perturbations of
$q_{35}$ and $q_{53}$. Set $q_{12}=q_{52}=2$ and all
other unperturbed rates to one.

Writing $x=q_{35}$ and $y=q_{53}$, the rooted-forest
representations give
\begin{equation}\label{eq:asymmetry_explicit_fluxes}
	\begin{aligned}
		\Delta(x,y)&=184+71x+100y,\\
		w_{c_1}(x,y)&=\frac{12+6y}{\Delta(x,y)},\\
		w_{c_2}(x,y)&=\frac{12+4x+6y}{\Delta(x,y)}.
	\end{aligned}
\end{equation}
When $y=1$ and $x$ is varied, the slope relating
$w_{c_2}$ to $w_{c_1}$ is
\[
\frac{\partial_x w_{c_2}}{\partial_x w_{c_1}}
=\frac19.
\]
When $x=1$ and $y$ is varied, the corresponding slope is
\[
\frac{\partial_y w_{c_2}}{\partial_y w_{c_1}}
=-\frac7{33}.
\]
Thus, the two single-rate perturbations give different
affine relations between the same cycle fluxes.

Both responses pass through the point corresponding to
$x=y=1$, but their slopes differ. Consequently, the joint
response of $(w_{c_1},w_{c_2})$ under variation of both
rates is not contained in an affine line and has affine
dimension two.

The slope asymmetry also holds for net cycle fluxes.
Since a cycle and its reverse have the same rooted-forest
factor, their flux ratio depends only on the rates along
the cycle. For the fixed rates chosen here,
$w_{c_i^-}=w_{c_i}/2$ for $i=1,2$, independently of
$q_{35}$ and $q_{53}$. Thus net cycle fluxes $j_{c_i}=w_{c_i}/2$:
both coordinates are rescaled by the same factor, leaving
the slopes unchanged at $1/9$ and $-7/33$ under the
two perturbations.

\section{Further analysis of the five-state example}
\label{app:dimension}

Here we give further details for the five-state network
in Fig.~\ref{fig:appB_example}. Its bidirectional edges are
\[
\begin{gathered}
\{1\leftrightarrow2,\,
2\leftrightarrow3,\,
1\leftrightarrow3,\,
1\leftrightarrow4,\\
2\leftrightarrow4,\,
2\leftrightarrow5,\,
3\leftrightarrow5\}.
\end{gathered}
\]
The controlled rates are $q_{12}$ and $q_{23}$.

Consider the following three directed cycles of length $3$: $c_1 = (1, 2, 3)$, $c_2 = (1, 2, 4)$, and $c_3 = (2, 3, 5)$. The rooted spanning-forest representation gives their cycle fluxes in the form:
\begin{equation}
	\begin{aligned}
		w_{c_1}&=\frac{Aq_{12}q_{23}}{\Delta},\\
		w_{c_2}&=\frac{Bq_{12}}{\Delta},\\
		w_{c_3}&=\frac{Cq_{12}q_{23}+Dq_{23}}{\Delta},
	\end{aligned}
\end{equation}
with the global denominator $\Delta = a q_{12} q_{23} + b q_{12} + c q_{23} + d$ and the coefficients $a, b, c, d, A, B, C, D > 0$ independent of $q_{12}$ and $q_{23}$.

In the basis $\mathcal B$, the coefficient matrix satisfies
\[
\det
\begin{pmatrix}
	A&0&0&0\\
	0&B&0&0\\
	C&0&D&0\\
	a&b&c&d
\end{pmatrix}
=ABDd>0.
\]
The rank criterion therefore gives affine dimension three
for every positive choice of the unperturbed rates.

The same example also yields a three-dimensional affine
hull for net cycle fluxes. With all unperturbed rates
equal to one,
\[
\begin{aligned}
	j_{c_1}&=\frac{4q_{12}q_{23}-4}{\Delta},\\
	j_{c_2}&=\frac{5q_{12}-5}{\Delta},\\
	j_{c_3}&=\frac{2q_{12}q_{23}-2q_{12}+3q_{23}-3}{\Delta}.
\end{aligned}
\]
In the basis $(q_{12}q_{23},q_{12},q_{23},1)$,
\[
\det
\begin{pmatrix}
	4&0&0&-4\\
	0&5&0&-5\\
	2&-2&3&-3\\
	6&23&15&61
\end{pmatrix}
=6300\ne0.
\]
Thus, the joint response of $(j_{c_1},j_{c_2},j_{c_3})$
has affine dimension three.


\end{document}